\documentclass[conference]{IEEEtran}
\IEEEoverridecommandlockouts

\usepackage{cite}
\usepackage{amsmath,amssymb,amsfonts}
\usepackage{algorithm}
\usepackage{algorithmic}
\usepackage{graphicx}
\usepackage{textcomp}
\usepackage{xcolor}
\usepackage{booktabs}
\usepackage{url}

\newtheorem{lemma}{Lemma}

\begin{document}

\title{DRL for Joint UAV Trajectory, Active RIS Configuration, and Power Control in CoMP Networks}

\author{\IEEEauthorblockN{Muhammad Iqbal\IEEEauthorrefmark{1}, Tabinda Ashraf\IEEEauthorrefmark{1}, Mohaned Adel Alamer\IEEEauthorrefmark{2},\\
Ali Hassan Sodhro\IEEEauthorrefmark{3}, Ayaz Ahmad\IEEEauthorrefmark{2}, Adel Aldalbahi\IEEEauthorrefmark{2},\\
and Jen-Yi Pan\IEEEauthorrefmark{1}}
\IEEEauthorblockA{\IEEEauthorrefmark{1}Department of Communications Engineering, National Chung Cheng University, Taiwan}
\IEEEauthorblockA{\IEEEauthorrefmark{2}Department of Electrical Engineering, King Faisal University, Saudi Arabia}
\IEEEauthorblockA{\IEEEauthorrefmark{3}Department of Computer Science, Kristianstad University, Sweden}
}

\maketitle

\begin{abstract}
This paper proposes a deep reinforcement learning (DRL) framework for joint optimization in active reconfigurable intelligent surface (RIS)-assisted terrestrial--non-terrestrial (TN--NTN) networks. A multi-output Proximal Policy Optimization (PPO) architecture is developed to simultaneously control UAV trajectory, RIS phase--amplitude configuration, and user power allocation under both non-orthogonal multiple access (NOMA) and orthogonal multiple access (OMA) schemes. The resulting non-convex problem is formulated as a constrained Markov decision process and solved via a Lagrangian-based policy optimization approach that enforces sensing and mobility constraints during training. Simulation results demonstrate stable convergence and show that the proposed framework achieves up to 60\% higher spectral efficiency than OMA, while significantly improving edge-user performance through coordinated UAV positioning and active RIS amplification. These results highlight the effectiveness of DRL-based joint control for next-generation TN--NTN and 6G networks.
\end{abstract}


\section{Introduction}
The rapid increase in wireless devices and data-intensive applications has intensified the demand for high-capacity, spectrum-efficient, and low-latency communication systems. Conventional orthogonal multiple access (OMA) schemes, which allocate orthogonal time--frequency resources to each user, have become insufficient in dense network scenarios. In contrast, non-orthogonal multiple access (NOMA) enables multiple users to share the same time--frequency resources through power-domain multiplexing and successive interference cancellation (SIC), thereby improving spectral efficiency and user connectivity~\cite{harounabadi2023,liu2022ris}. However, NOMA's performance is highly sensitive to user channel disparity and power allocation, often resulting in reduced fairness compared with OMA. Hence, developing a dynamic, fairness-aware control mechanism for NOMA-based systems remains a critical challenge.

At the same time, users located near cell boundaries frequently experience severe inter-cell interference. Coordinated multi-point (CoMP) transmission has emerged as an effective approach to mitigate such interference by allowing multiple base stations (BSs) to jointly coordinate transmission and reception. CoMP significantly enhances cell-edge performance and spectral efficiency, especially in multi-user, interference-limited environments~\cite{umer2023star}. When combined with advanced reconfigurable technologies, CoMP can further leverage spatial diversity to enhance connectivity across both terrestrial and aerial segments.

Recently, reconfigurable intelligent surfaces (RIS) have gained considerable attention as a low-cost solution for manipulating electromagnetic propagation. By reconfiguring phase or amplitude responses of reflective elements, RISs can intelligently control wireless environments to improve link quality and coverage. Active RIS (A-RIS) extends this concept by integrating low-power amplifiers within reflective elements to compensate for double-fading effects and enable dynamic gain control~\cite{ge2022active,iqbal2025adaptive,ratul2023adaptive}. Meanwhile, unmanned aerial vehicles (UAVs) have emerged as agile aerial communication platforms capable of providing flexible and rapid coverage adaptation, particularly in dynamic or disaster-prone areas. Integrating UAVs with active and passive RISs offers a powerful three-dimensional (3D) propagation control mechanism. However, such integration also introduces non-convex coupling between UAV trajectory, RIS phase--amplitude configuration, and user power allocation, rendering traditional optimization approaches computationally prohibitive.

Although UAV-assisted networks with passive RISs have been widely studied, most existing works either neglect the active RIS amplification component or rely on static optimization frameworks that assume full channel state information (CSI) and perfect interference coordination. Active RISs, by contrast, provide additional tunable parameters that can enhance both the desired signal and coverage uniformity, particularly in interference-limited CoMP scenarios. In~\cite{zhang2022active}, active RISs were shown to mitigate multiplicative fading and achieve significant rate improvements compared with passive RISs. Nevertheless, the joint optimization of UAV trajectory, RIS amplification, and NOMA power allocation under realistic CoMP settings remains largely unexplored~\cite{umer2025ris,mohsin2025drl}.

Traditional optimization methods such as alternating optimization, semidefinite relaxation, or fractional programming require iterative convex approximations and deterministic models~\cite{wu2018irs}. These techniques struggle to scale in high-dimensional, stochastic environments characterized by fast-fading channels, dynamic topologies, and uncertain interference patterns. To overcome these limitations, deep reinforcement learning (DRL) offers a data-driven alternative capable of learning optimal control policies directly through interaction with the environment. DRL has demonstrated success in UAV path planning, beamforming, and resource allocation~\cite{liu2022isac,achiam2017cpo,schulman2017ppo}; however, most existing frameworks handle single-action domains or rely on discrete state representations that cannot simultaneously capture mobility, phase control, and power adaptation.

Motivated by these challenges, this paper proposes a unified DRL-based framework that jointly optimizes UAV trajectory, active and terrestrial RIS configurations, and user power allocation in a CoMP downlink network. We develop a multi-output Proximal Policy Optimization (PPO) architecture that decomposes the policy into three coordinated control heads UAV motion, RIS configuration, and power allocation trained simultaneously using continuous state feedback. A Lagrangian variant is further introduced to manage sensing SNR and UAV flight constraints adaptively, ensuring safe and stable learning. The proposed system enables direct comparison between NOMA and OMA modes, revealing the trade-offs between spectral efficiency and fairness across varying transmit power levels.

The main contributions of this paper are: We propose a unified DRL-based framework for joint optimization of UAV trajectory, active/passive RIS configuration, and downlink power allocation in CoMP-enabled TN--NTN networks under both NOMA and OMA schemes. We develop a multi-output PPO architecture with a shared actor--critic backbone and three coordinated control heads (UAV mobility, RIS configuration, and power allocation), enabling simultaneous optimization of spatial and communication parameters. A constraint-aware reward design combined with Lagrangian dual updates is introduced to enforce sensing-SNR and UAV mobility constraints during training, eliminating the need for manual penalty tuning. Extensive simulations demonstrate that the proposed framework achieves up to 60\% higher spectral efficiency than OMA, while significantly improving edge-user performance and maintaining high fairness.

\section{System Model}
We consider a downlink coordinated multi-point (CoMP) communication system consisting of terrestrial and aerial components. A set of cooperating base stations (BSs) $\mathcal{B}=\{1,\dots,B\}$ jointly serves ground users $\mathcal{K}=\{1,\dots,K\}$ distributed over a two-dimensional area.

To enhance coverage and spectral efficiency, two reconfigurable intelligent surfaces (RISs) are deployed: (i) a fixed terrestrial RIS $\mathrm{RIS}_{\mathrm{t}}$ mounted on a building facade, and (ii) a UAV-mounted \emph{active} RIS $\mathrm{RIS}_{\mathrm{a}}$ that dynamically adjusts its position in a bounded three-dimensional region $\mathcal{R}$.

Both RISs operate in reflection mode and assist CoMP transmission by reconfiguring the wireless propagation environment.

\subsection{Node Locations and UAV Mobility}
The coordinates of BSs, users, and RISs are defined as:
\begin{align}
\mathbf{q}_b &= (x_b, y_b, H_b), \quad b\in\mathcal{B},\\
\mathbf{u}_k &= (x_k, y_k, 0), \quad k\in\mathcal{K},\\
\mathbf{r}_{\mathrm{t}} &= (x_{\mathrm{t}}, y_{\mathrm{t}}, H_{\mathrm{t}}),\\
\mathbf{r}_{\mathrm{a}}[t] &= (x_{\mathrm{a}}[t], y_{\mathrm{a}}[t], H_{\mathrm{a}}[t]).
\end{align}
Time is divided into discrete slots $t=1,\dots,T$. The UAV trajectory is constrained by:
\begin{align}
\|\mathbf{r}_{\mathrm{a}}[t+1]-\mathbf{r}_{\mathrm{a}}[t]\| &\le v_{\max}\Delta t,\\
H_{\min} \le H_{\mathrm{a}}[t] &\le H_{\max},
\end{align}
and must avoid restricted regions:
\begin{equation}
\|\mathbf{r}_{\mathrm{a}}[t]-\mathbf{o}_i\| \ge d_{\min}.
\end{equation}

\subsection{Channel Model}
All wireless links experience large-scale path loss and small-scale fading. The channel coefficient between nodes $i$ and $j$ is modeled as:
\begin{equation}
h_{i,j}(t)=\sqrt{\beta_0\, d_{i,j}^{-\alpha}}\; g_{i,j}(t),
\end{equation}
where $d_{i,j}$ is the Euclidean distance and $\alpha$ is the path-loss exponent.

The small-scale fading component is given by a Rician model for LoS links and Rayleigh model for NLoS links:
\begin{equation}
g_{i,j}(t)=\sqrt{\frac{\kappa}{1+\kappa}}\,g_{i,j}^{\mathrm{LoS}}(t)+\sqrt{\frac{1}{1+\kappa}}\,g_{i,j}^{\mathrm{NLoS}}(t),
\end{equation}
where $\kappa$ denotes the Rician factor.

\subsection{RIS Signal Model}
The terrestrial RIS is modeled as:
\begin{equation}
\boldsymbol{\Theta}_{\mathrm{t}}=\mathrm{diag}\left(e^{j\theta_1},\dots,e^{j\theta_N}\right).
\end{equation}
The aerial active RIS is defined as:
\begin{equation}
\boldsymbol{\Theta}_{\mathrm{a}}[t]=\mathrm{diag}\left(\rho_1 e^{j\phi_1[t]},\dots,\rho_N e^{j\phi_N[t]}\right),
\end{equation}
where $\rho_n$ and $\phi_n[t]$ represent amplitude and phase control.
The active RIS applies amplification:
\begin{equation}
\mathbf{P}[t]=\mathrm{diag}(p_1[t],\dots,p_N[t]).
\end{equation}
The reflected signal is:
\begin{equation}
\mathbf{y}_{\mathrm{a}}[t]=\mathbf{P}[t]\boldsymbol{\Theta}_{\mathrm{a}}[t]\mathbf{x}[t]+\mathbf{P}[t]\boldsymbol{\Theta}_{\mathrm{a}}[t]\mathbf{v}[t],
\end{equation}
where $\mathbf{v}[t]\sim\mathcal{CN}(0,\sigma_{\mathrm{a}}^2\mathbf{I})$ is amplification noise.

\subsection{Effective Channel Model}
The effective channel from BS $b$ to user $k$ includes direct and RIS-assisted components:
\begin{equation}
\begin{split}
h^{\mathrm{eff}}_{b,k}(t) = {} & h^{(\mathrm{d})}_{b,k}(t)+\mathbf{h}^{H}_{\mathrm{t}\to k}(t)\boldsymbol{\Theta}_{\mathrm{t}}\mathbf{h}_{b\to\mathrm{t}}(t)\\
&+\mathbf{h}^{H}_{\mathrm{a}\to k}(t)\mathbf{P}[t]\boldsymbol{\Theta}_{\mathrm{a}}[t]\mathbf{h}_{b\to\mathrm{a}}(t).
\end{split}
\end{equation}

\subsection{Signal Transmission Model}
The transmitted signal at BS $b$ is:
\begin{equation}
x_b[t]=\sum_{k\in\mathcal{K}}\sqrt{p_{b,k}[t]}\,s_k[t],
\end{equation}
subject to:
\begin{equation}
\sum_{k} p_{b,k}[t]\le P_T.
\end{equation}

\subsection{Multiple Access Schemes}
\subsubsection{NOMA}
In NOMA, users share the same resource and are separated via power-domain multiplexing. The SINR is:
\begin{equation}
\mathrm{SINR}^{\mathrm{NOMA}}_k(t)=\frac{|h^{\mathrm{eff}}_{b,k}(t)|^2 p_{b,k}[t]}{\sum_{j>k}|h^{\mathrm{eff}}_{b,k}(t)|^2 p_{b,j}[t]+\sigma^2}.
\end{equation}
The achievable rate is:
\begin{equation}
R^{\mathrm{NOMA}}_k(t)=\log_2\!\big(1+\mathrm{SINR}^{\mathrm{NOMA}}_k(t)\big).
\end{equation}

\subsubsection{OMA}
In OMA, users are allocated orthogonal resources:
\begin{equation}
R^{\mathrm{OMA}}_k(t)=\beta_k[t]\log_2\!\left(1+\frac{|h^{\mathrm{eff}}_{b,k}(t)|^2 P_T}{\sigma^2}\right)
\end{equation}
where $\sum_k\beta_k[t]\le 1$.

\subsection{Performance Metrics}
The system sum-rate is:
\begin{equation}
R_{\mathrm{sum}}(t)=\sum_{k\in\mathcal{K}} w_k R_k(t).
\end{equation}
Fairness is evaluated using Jain's index:
\begin{equation}
J=\frac{(\sum_k \bar{R}_k)^2}{K\sum_k\bar{R}_k^2},
\end{equation}
where $\bar{R}_k=\frac{1}{T}\sum_{t=1}^{T}R_k(t)$.

The system aims to maximize long-term sum-rate while maintaining fairness and satisfying system constraints.

\section{Problem Formulation}
This section formulates the joint optimization problem for UAV trajectory design, active and terrestrial RIS configuration, and downlink power allocation in the considered CoMP-enabled TN--NTN system. The objective is to maximize the long-term weighted sum-rate while satisfying UAV mobility, RIS hardware, transmit power, QoS, NOMA decoding, and sensing constraints.

Over the time horizon $t=1,\dots,T$, the optimization variables are defined as:
\begin{align}
\mathbf{T} &= \{\mathbf{r}_{\mathrm{a}}[t]\}_{t=1}^{T},\\
\boldsymbol{\Theta}_{\mathrm{t}} &= \mathrm{diag}\left(e^{j\theta_1},\dots,e^{j\theta_N}\right),\\
\boldsymbol{\Theta}_{\mathrm{a}}[t] &= \mathrm{diag}\left(\rho_1 e^{j\phi_1[t]},\dots,\rho_N e^{j\phi_N[t]}\right),\\
\mathbf{P}[t] &= \mathrm{diag}\left(p_1[t],\dots,p_N[t]\right),\\
\mathbf{p}_b[t] &= \left(p_{b,1}[t],\dots,p_{b,K}[t]\right),\\
\boldsymbol{\beta}[t] &= \left(\beta_1[t],\dots,\beta_K[t]\right).
\end{align}

The achievable rate of user $k$ at time slot $t$ is given by:
\begin{equation}
R_k[t]=\begin{cases}
R^{\mathrm{NOMA}}_k[t], & \zeta=\mathrm{NOMA},\\
\beta_k[t]\log_2\left(1+\mathrm{SINR}^{\mathrm{OMA}}_k[t]\right), & \zeta=\mathrm{OMA},
\end{cases}
\end{equation}
where $\zeta$ denotes the selected multiple access scheme.

The instantaneous weighted sum-rate is:
\begin{equation}
U[t]=\sum_{k\in\mathcal{K}} w_k R_k[t].
\end{equation}

The objective is:
\begin{equation}
\max \sum_{t=1}^{T}\sum_{k\in\mathcal{K}} w_k R_k[t].
\end{equation}

The joint optimization problem is:
\begin{align}
(\mathbf{P0}):\ \max_{\substack{\mathbf{T},\boldsymbol{\Theta}_{\mathrm{t}},\{\boldsymbol{\Theta}_{\mathrm{a}}[t]\},\\ \{\mathbf{P}[t]\},\{\mathbf{p}_b[t]\},\{\boldsymbol{\beta}[t]\},\zeta}}\quad
& \sum_{t=1}^{T}\sum_{k\in\mathcal{K}} w_k R_k[t] \\
\text{s.t.}\quad & \sum_k p_{b,k}[t]\le P_T, \\
& p_{b,k}[t]\ge 0, \\
& P_{\mathrm{RIS}}[t]\le P_{\mathrm{RIS}}^{\max}, \\
& \|\mathbf{r}_{\mathrm{a}}[t+1]-\mathbf{r}_{\mathrm{a}}[t]\|\le v_{\max}\Delta t, \\
& H_{\min}\le H_{\mathrm{a}}[t]\le H_{\max}, \\
& \|\mathbf{r}_{\mathrm{a}}[t]-\mathbf{o}_i\|\ge d_{\min}, \\
& \theta_n,\phi_n[t]\in[0,2\pi), \\
& 0\le\rho_n\le\rho_{\max}, \\
& 1\le p_n[t]\le p_{\max}, \\
& \sum_k \beta_k[t]\le 1, \\
& 0\le(\beta_k[t])\le 1, \\
& R_k[t]\ge R_k^{\min}, \\
& \log_2\!\Big(1+\mathrm{SINR}^{\mathrm{NOMA}}_{u\to v}[t]\Big)\ge R_v^{\min}, \\
& \gamma_{\mathrm{sens}}[t]\ge\gamma_{\mathrm{th}}.
\end{align}

Constraint (32) ensures that the total transmit power of each base station does not exceed the maximum available power $P_T$. Constraint (33) guarantees that all allocated powers are non-negative. Constraint (34) limits the total power consumption of the active RIS, including amplification and circuit power. Constraint (35) restricts the UAV movement between consecutive time slots according to the maximum velocity. Constraint (36) confines the UAV altitude within the allowable range. Constraint (37) ensures that the UAV avoids restricted or no-fly zones. Constraint (38) defines the allowable phase shift range of RIS elements. Constraint (39) limits the amplitude reflection coefficient of active RIS elements. Constraint (40) constrains the amplification factor of each RIS element. Constraint (41) ensures that the total orthogonal resource allocation does not exceed the available bandwidth. Constraint (42) guarantees valid resource allocation for each user. Constraint (43) enforces minimum QoS requirements for all users. Constraint (44) ensures successful SIC decoding in NOMA systems. Constraint (45) guarantees that sensing performance remains above the required threshold.

\subsection{Feasibility of SIC Decoding}
\begin{lemma}[Sufficient SIC Ordering]
For a two-user NOMA pair $(k_1,k_2)$ with $|h^{\mathrm{eff}}_{b,k_1}|^2<|h^{\mathrm{eff}}_{b,k_2}|^2$, if the decoding order follows ascending channel gain and
\begin{equation}
p_{b,k_1}\ge\Gamma_{\mathrm{th}}\frac{|h^{\mathrm{eff}}_{b,k_1}|^2}{|h^{\mathrm{eff}}_{b,k_2}|^2}\,p_{b,k_2},
\end{equation}
then SIC at user $k_2$ is feasible.
\end{lemma}

\begin{IEEEproof}
The SINR for decoding the weak user's signal at the strong user is
\begin{equation}
\mathrm{SINR}_{k_2\to k_1}=\frac{|h^{\mathrm{eff}}_{b,k_2}|^2 p_{b,k_1}}{|h^{\mathrm{eff}}_{b,k_2}|^2 p_{b,k_2}+\sigma^2}.
\end{equation}
If this exceeds $\Gamma_{\mathrm{th}}=2^{R^{\min}_{k_1}}-1$, successful SIC is guaranteed.
\end{IEEEproof}

\subsection{Problem Characteristics}
The formulated problem is highly non-convex due to the coupling between UAV trajectory, RIS configuration, and power allocation, as well as nonlinear SINR expressions and NOMA decoding dependencies. Therefore, conventional optimization techniques are inefficient, motivating the use of deep reinforcement learning.

\section{Reinforcement Learning Formulation and Algorithms}
Due to the non-convexity and dynamic nature of problem (31), conventional optimization methods are computationally prohibitive. Therefore, we reformulate the problem as a constrained Markov decision process (CMDP) and solve it using deep reinforcement learning.

\subsection{CMDP Formulation}
The joint UAV trajectory, RIS configuration, and power allocation problem is modeled as a CMDP defined by:
\begin{equation*}
\mathcal{M}=(\mathcal{S},\mathcal{A},P,r,c,\gamma),
\end{equation*}
where $\mathcal{S}$, $\mathcal{A}$, $P$, $r$, $c$, and $\gamma$ denote the state space, action space, transition probability, reward function, cost function, and discount factor, respectively.

The objective is to learn a policy $\pi(a|s)$ that maximizes:
\begin{equation}
\max_{\pi}\ \mathbb{E}_{\pi}\left[\sum_{t=1}^{T}\gamma^{t-1}\sum_k w_k R_k[t]\right]
\end{equation}
subject to:
\begin{equation}
\mathbb{E}_{\pi}[c_j(s_t,a_t)]\le 0,\quad\forall j,
\end{equation}
where $c_j$ captures constraint violations such as sensing, UAV mobility, and RIS power.

\subsection{State Space}
The system state at time step $t$ is:
\begin{equation}
s_t=\left[\mathbf{r}_{\mathrm{a}}[t],\mathbf{u}_1{:}\mathbf{u}_K,\mathbf{q}_1{:}\mathbf{q}_B,\mathbf{R}_t,\mathbf{P}_t,\gamma_{\mathrm{sens}}[t],a_{t-1}\right].
\end{equation}
This representation captures spatial configuration, system performance, sensing quality, and temporal dependency.

\subsection{Action Space}
The action is defined as:
\begin{equation}
a_t=\left[a_t^{\mathrm{uav}},a_t^{\mathrm{ris}},a_t^{\mathrm{pow}}\right],
\end{equation}
where:
\begin{itemize}
\item $a_t^{\mathrm{uav}}$: UAV movement $(\Delta x,\Delta y,\Delta h)$
\item $a_t^{\mathrm{ris}}$: RIS phase and amplitude control
\item $a_t^{\mathrm{pow}}$: transmit power allocation
\end{itemize}
All actions are continuous and normalized using $\tanh$.

\subsection{Reward and Constraint Design}
The reward is defined as:
\begin{equation}
r_t=\sum_k w_k R_k[t]-\lambda_{\mathrm{s}}[\gamma_{\mathrm{th}}-\gamma_{\mathrm{sens}}[t]]_+-\lambda_{\mathrm{oob}}I_{\mathrm{oob}}(t),
\end{equation}
where:
\begin{itemize}
\item First term maximizes sum-rate (objective (31))
\item Second term enforces sensing constraint (45)
\item Third term penalizes UAV violations (35), (37)
\end{itemize}
Constraint cost is:
\begin{equation}
c_t=[\gamma_{\mathrm{th}}-\gamma_{\mathrm{sens}}[t]]_+.
\end{equation}

\subsection{Policy Network Architecture}
A multi-output actor--critic network is used:
\begin{itemize}
\item Shared encoder (feature extraction)
\item Three actor heads (UAV, RIS, Power)
\item Critic network $V(s_t)$
\end{itemize}
Each actor outputs Gaussian parameters for continuous action sampling.

\subsection{Proximal Policy Optimization}
The PPO objective is:
\begin{equation}
\mathcal{L}_{\mathrm{PPO}}=\mathbb{E}_t\left[\min\left(\rho_t A_t,\mathrm{clip}(\rho_t,1-\epsilon,1+\epsilon)A_t\right)\right],
\end{equation}
where:
\begin{equation*}
\rho_t=\frac{\pi_\theta(a_t|s_t)}{\pi_{\theta_{\mathrm{old}}}(a_t|s_t)}.
\end{equation*}
Advantages are computed using GAE:
\begin{align}
\delta_t &= r_t+\gamma V(s_{t+1})-V(s_t),\\
A_t &= \sum_{l=0}^{\infty}(\gamma\lambda)^l\delta_{t+l}.
\end{align}

\subsection{Lagrangian-Based Constraint Handling}
The constrained optimization is handled using Lagrangian PPO:
\begin{equation}
\mathcal{L}_{\mathrm{Lag}}=\mathbb{E}_t\left[\min(\rho_t(A_t-\eta c_t),\mathrm{clipped})\right].
\end{equation}
The multiplier is updated as:
\begin{equation}
\eta\leftarrow[\eta+\alpha_\eta(\bar{c}-C_{\mathrm{target}})]_+.
\end{equation}

\subsection{Algorithm Summary}
The overall training procedure is summarized in Algorithm~\ref{alg:ppo}. The algorithm iteratively collects environment interactions and updates the policy using PPO, while enforcing constraints through Lagrangian updates.

\begin{algorithm}[!t]
\caption{Multi-Output Lagrangian PPO for UAV--RIS--Power Optimization}
\label{alg:ppo}
\begin{algorithmic}[1]
\small
\STATE Initialize $\theta$, $\psi$, $\eta\leftarrow 0$
\FOR{each iteration}
\STATE Collect trajectories $(s_t,a_t,r_t,c_t)$
\STATE Compute advantages $A_t$ using GAE
\FOR{each epoch}
\STATE Compute ratio $\rho_t$
\STATE Update actor using PPO loss with constraint term
\STATE Update critic using value loss
\ENDFOR
\STATE Update $\eta$ using dual update
\STATE Update old policy
\ENDFOR
\STATE Output trained policy
\end{algorithmic}
\end{algorithm}

\begin{table}[!t]
\centering
\caption{Training Configuration}
\label{tab:config}
\scriptsize
\begin{tabular}{lc}
\toprule
\textbf{Component} & \textbf{Setting} \\
\midrule
Algorithm & Multi-Output Lagrangian PPO (Alg.~\ref{alg:ppo}) \\
Actor structure & Shared encoder + 3 heads (UAV, RIS, Power) \\
Network layers & Fully connected [256, 128], $\tanh$ \\
Critic & Shared encoder + value head \\
Observation processing & Normalization enabled \\
Gradient clipping & Global norm = 5 \\
Episode length & $T=200$ \\
Batch size & 2048 \\
SGD epochs & 10 \\
Entropy regularization & $\beta=0.001$ \\
Value loss coefficient & $c_v=0.5$ \\
Power control (NOMA) & Simplex allocation scaled to $P_T$ \\
Power control (OMA) & Scalar power + resource fractions \\
UAV control & $(\Delta x,\Delta y,\Delta h)$ with $v_{\max}\Delta t$ \\
Constraint handling & Lagrangian dual updates \\
Dual update step & $\alpha_\eta=0.01$ \\
\bottomrule
\end{tabular}
\end{table}

\subsection{Discussion}
As shown in Algorithm~\ref{alg:ppo}, the proposed framework jointly optimizes UAV trajectory, RIS configuration, and power allocation within a unified CMDP. The integration of PPO with Lagrangian constraint handling enables stable training while satisfying system constraints.

By directly learning from interactions, the approach effectively handles the non-convexity of problem (31), achieving scalable and robust performance.

\section{Results and Discussion}
The performance results presented in this section are obtained using the training procedure described in Algorithm~\ref{alg:ppo}. The proposed multi-output Lagrangian PPO framework is evaluated under both NOMA and OMA transmission modes across six transmit power levels $P_T\in\{5,10,15,20,25,30\}$~dBm. Results are averaged over three independent random seeds to ensure statistical reliability. Training configuration details are summarized in Table~\ref{tab:config}. The proposed framework uses a multi-output PPO architecture with Lagrangian-based constraint handling.

\begin{figure}[!t]
\centering
\includegraphics[width=0.9\columnwidth]{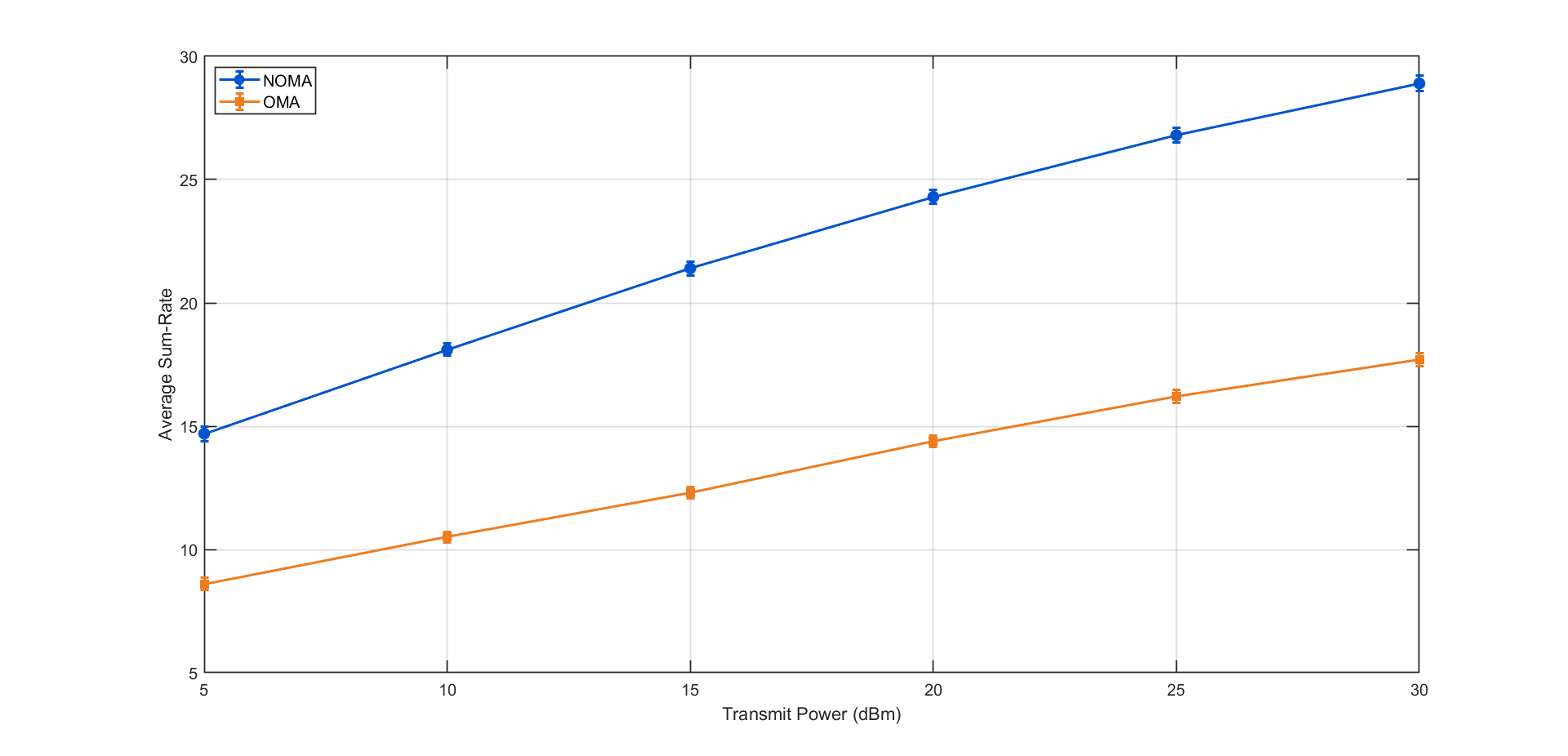}
\caption{Average sum-rate versus transmit power for NOMA and OMA schemes.}
\label{fig:sumrate}
\end{figure}

\begin{figure}[!t]
\centering
\includegraphics[width=0.9\columnwidth]{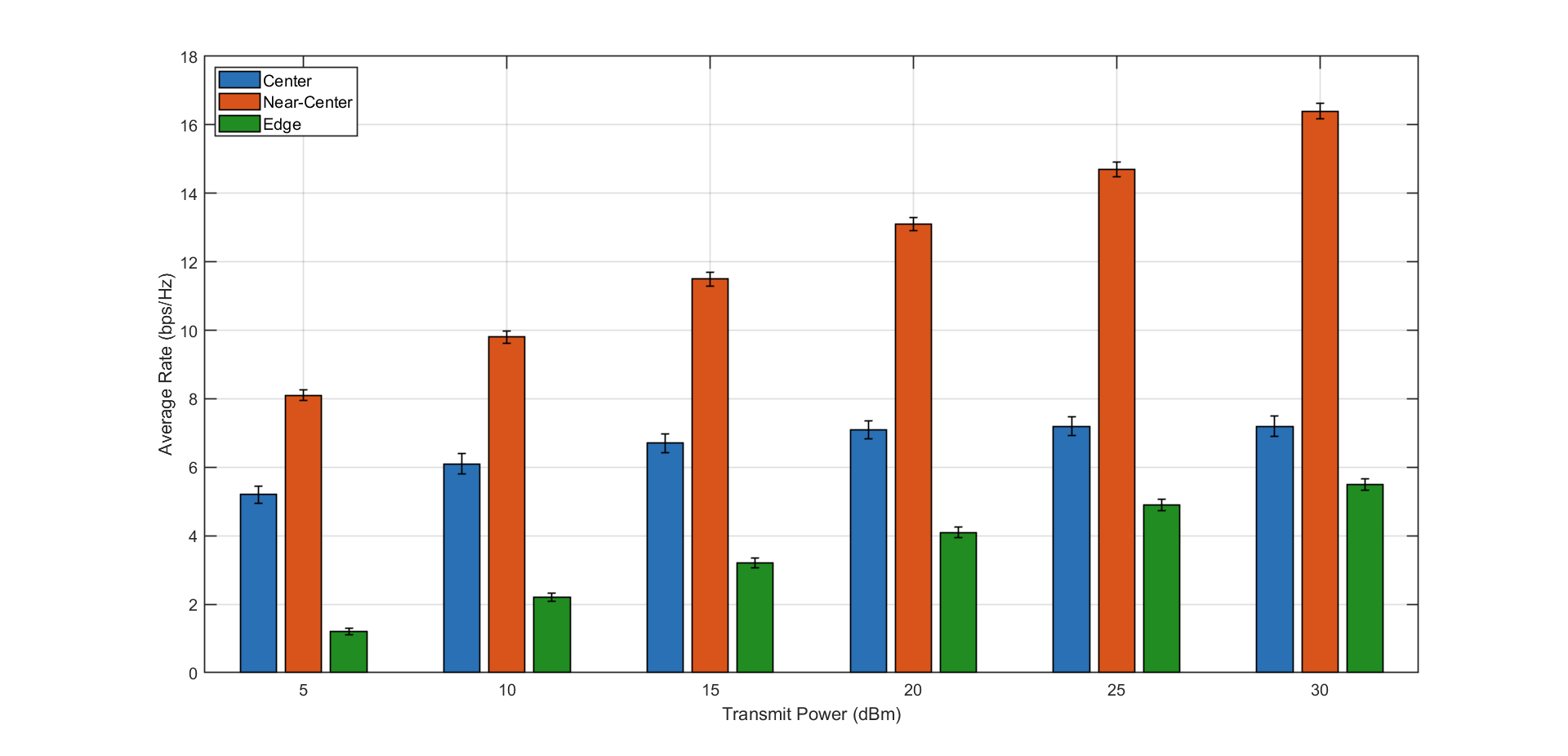}
\caption{Per-user average rate versus transmit power for center, near-center, and edge users.}
\label{fig:peruser}
\end{figure}

Fig.~\ref{fig:sumrate} shows the average sum-rate versus transmit power. The NOMA scheme consistently outperforms OMA, achieving up to \textbf{29~bps/Hz} at $P_T=30$~dBm compared to \textbf{18~bps/Hz}, corresponding to approximately \textbf{60\% gain} in spectral efficiency.

This improvement is mainly due to power-domain multiplexing in NOMA and the joint optimization of UAV trajectory and active RIS configuration, which enhances effective channel gains, especially for weaker users. At low transmit power, both schemes are noise-limited, resulting in a smaller gap, while at higher power levels, NOMA benefits more from flexible power allocation and interference management. The near-linear growth confirms efficient resource utilization without early saturation.

Fig.~\ref{fig:peruser} presents the per-user rate distribution. The near-center user achieves the highest rate, while the edge user initially suffers from weak channel conditions.

The proposed framework significantly improves edge-user performance, increasing from \textbf{1.2~bps/Hz} at $P_T=5$~dBm to \textbf{5.5~bps/Hz} at $P_T=30$~dBm. This gain is achieved through adaptive UAV positioning and active RIS amplification, which enhance LoS conditions and compensate for path loss. The narrow variance across runs indicates stable and robust policy learning.

\begin{figure}[!t]
\centering
\includegraphics[width=0.9\columnwidth]{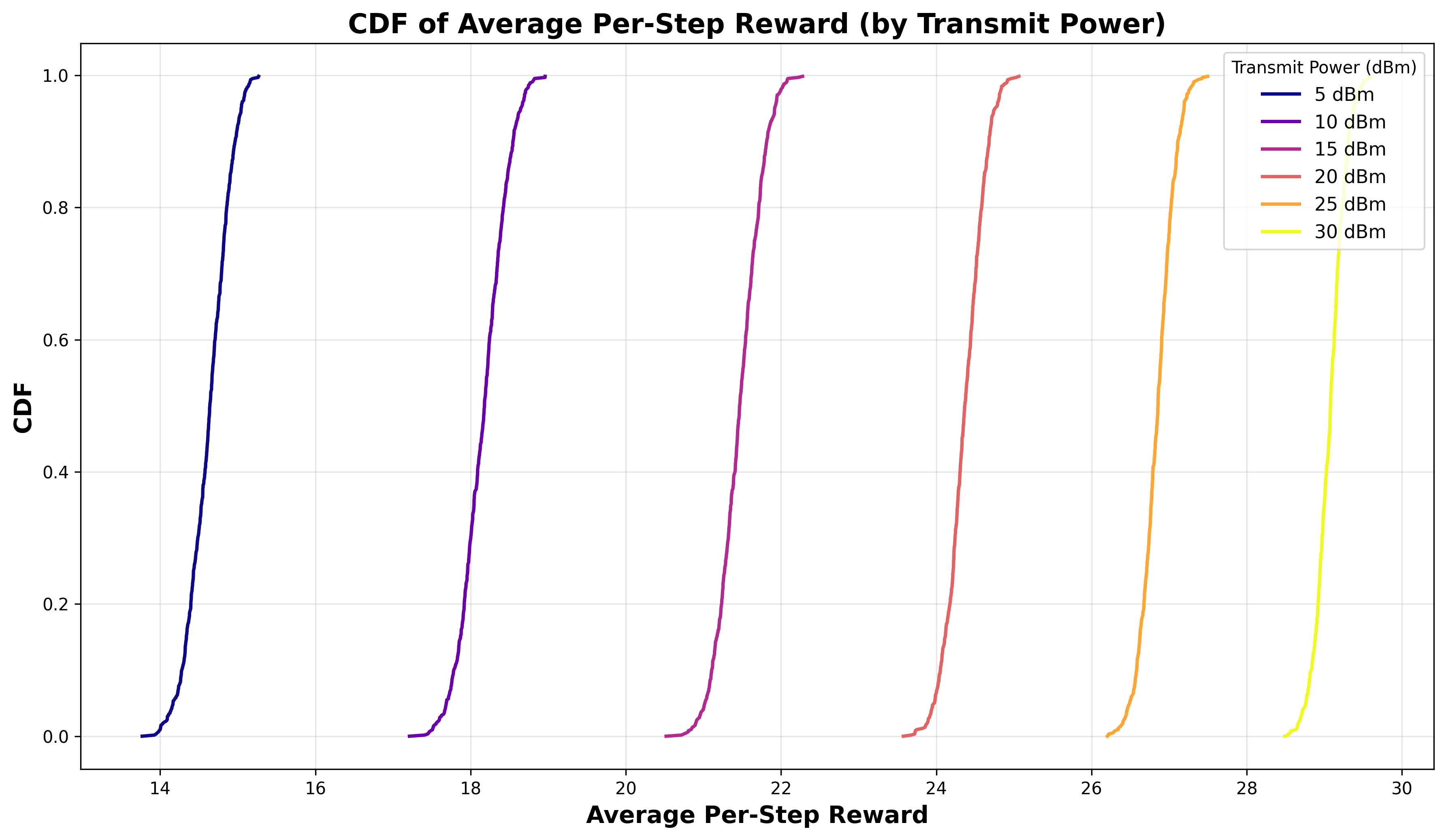}
\caption{CDF of average per-step reward for various transmit power levels.}
\label{fig:cdf}
\end{figure}

\begin{figure}[!t]
\centering
\includegraphics[width=0.9\columnwidth]{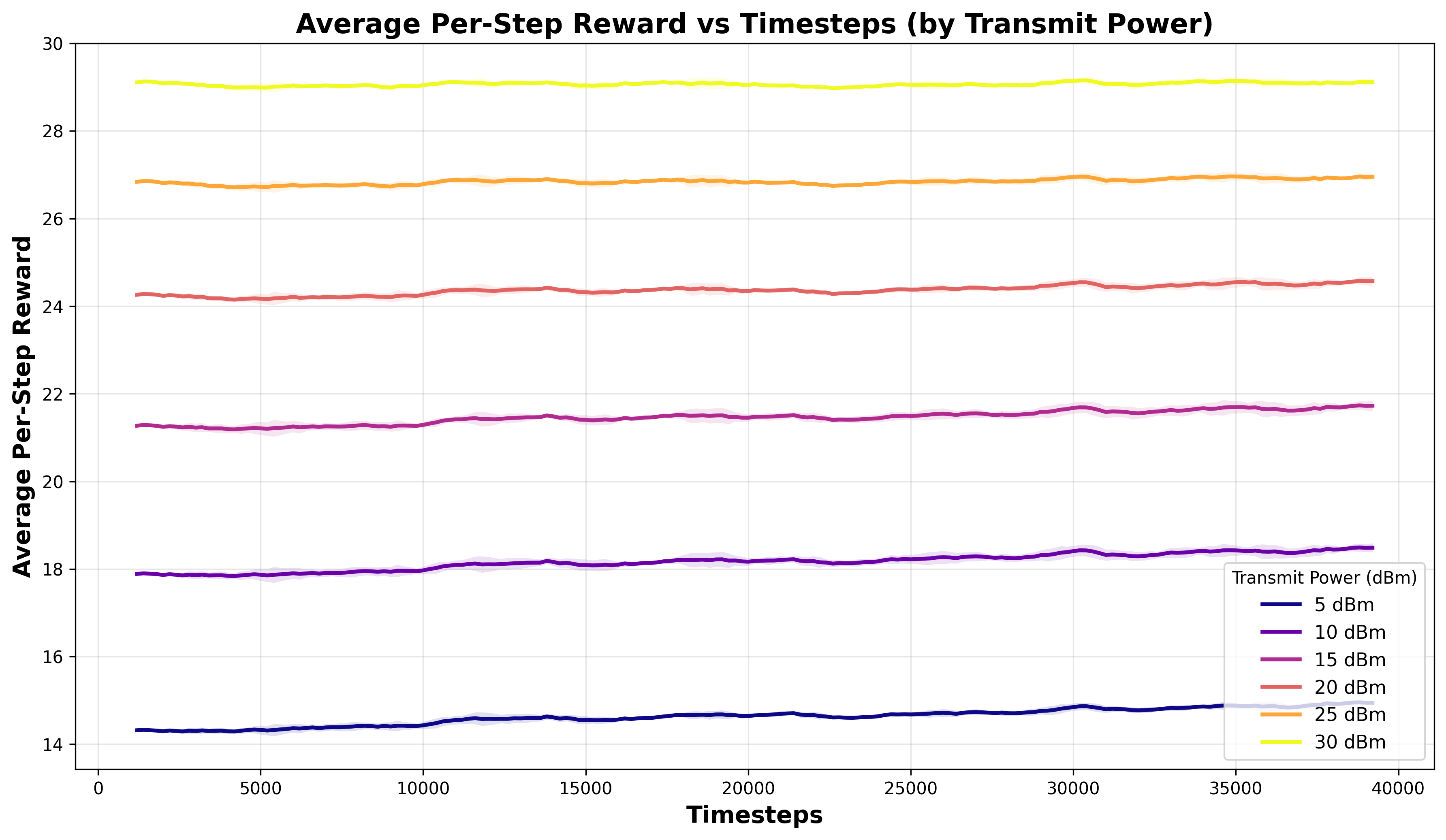}
\caption{Average per-step reward versus timesteps for different transmit power levels.}
\label{fig:reward}
\end{figure}

Figs.~\ref{fig:cdf} and~\ref{fig:reward} demonstrate the convergence behavior of the proposed algorithm. The CDF curves shift right as transmit power increases, indicating improved policy performance. At $P_T=30$~dBm, most rewards exceed 28, compared to around 14 at $P_T=5$~dBm.

The reward evolution remains smooth with minimal oscillations, confirming stable PPO convergence. The separation between curves shows that the policy adapts effectively to different power regimes. This stability is attributed to the clipped PPO objective and Lagrangian-based constraint handling, ensuring consistent and reliable learning.

The proposed framework achieves a strong balance between spectral efficiency, robustness, and adaptability.

\section{Conclusion}
This paper presented a deep reinforcement learning framework for joint optimization in UAV-assisted CoMP networks with active reconfigurable intelligent surfaces (RIS). A multi-output PPO-based controller was developed to simultaneously optimize UAV trajectory, RIS configuration, and power allocation under both NOMA and OMA schemes. By reformulating the problem as a constrained Markov decision process and incorporating Lagrangian-based constraint handling, the proposed approach enables stable and efficient policy learning in highly dynamic environments. Simulation results demonstrated that the proposed framework achieves up to 60\% higher spectral efficiency than OMA, while significantly enhancing edge-user performance through coordinated UAV positioning and active RIS amplification. The learned policy exhibits stable convergence and strong adaptability across varying transmit power levels. This work highlights the effectiveness of DRL for joint communication--control optimization in hybrid terrestrial--aerial networks and provides a scalable solution for future 6G systems. Future work will extend the framework to multi-UAV and multi-RIS scenarios under imperfect CSI and energy constraints.

\end{document}